\documentclass[aps,prl,reprint,superscriptaddress,longbibliography]{revtex4-2}
\usepackage[utf8]{inputenc}
\usepackage[T1]{fontenc}
\usepackage{graphicx}
\usepackage{amsmath,amssymb}
\usepackage{bm}
\usepackage[colorlinks=true,allcolors=blue]{hyperref}

\begin{document}

\title{Rotational Strong Coupling of Gas-Phase Molecules}

\newcommand{\MUaffil}{Department of Chemistry, University of Missouri, Columbia, Missouri 65211, USA}
\newcommand{\UNCGaffil}{Department of Chemistry \& Biochemistry, University of North Carolina at Greensboro, Greensboro, North Carolina 27412, USA}

\author{Yanan Liu}
\affiliation{\MUaffil}
\author{Abbas Behzadfar}
\affiliation{\MUaffil}
\author{Himari Eriguchi}
\affiliation{\UNCGaffil}
\author{Leemol Roy}
\affiliation{\UNCGaffil}
\author{Jibin Sudha Sobhanakumar}
\affiliation{\UNCGaffil}
\author{Arthur G. Suits}
\email{Contact author: suitsa@missouri.edu}
\affiliation{\MUaffil}
\author{Liam M. Duffy}
\email{Contact author: lmduffy@uncg.edu}
\affiliation{\UNCGaffil}

\date{\today}

\begin{abstract}
We demonstrate strong coupling of gas-phase rotational transitions to millimeter-wave cavities in free jets and at room temperature. N$_2$O transmission spectra yield a 1.24 MHz Rabi splitting, exceeding the 0.76 MHz polariton linewidth. OCS measurements reveal polariton beating during ring-up and ring-down, the latter also showing interference with free-induction decay attributed to uncoupled molecules. Room-temperature OCS measurements test collective coupling against a model with no adjustable scale factor. This platform enables studies of molecular polaritons under well-defined conditions.
\end{abstract}

\maketitle

\textit{Introduction}---Polaritons are hybrid light--matter states formed when a photon mode strongly couples to a material excitation~\cite{hopfield1958,bhuyan2023,yakovlev1975,kaluzny1983,thompson1992}. For a two-level system in a cavity this coupling hybridizes the cavity mode with a collective molecular excitation resulting in attenuation of cavity transmission on resonance and the appearance of upper and lower polariton peaks. Gas phase environments showing molecular strong coupling under well-defined conditions are key to investigating fundamental aspects of polaritonic systems and to opening new avenues for application of these phenomena~\cite{nelson2024}. Recent work from the Weichman group has demonstrated gas phase rovibrational strong coupling in methane~\cite{wright2023} and electronic strong coupling of iodine in Fabry--Pérot cavities~\cite{nelson2026}. Extending this to pure rotation opens access to low frequency molecular excitations and direct probe of coherent dynamics on experimentally accessible timescales.

Rotational transitions feature narrow, well-known transition strengths and thermal populations that can be accurately modeled. At mm-wave frequencies, this permits collective strong coupling to be directly compared to cavity loss and the coherent molecular response to the driving field and subsequent decay in real time. Achieving this requires sufficient molecular density and a suitable cavity configuration for optical access. We show that a pulsed free jet source employed in a cavity comprising concave partially-transmitting wire grid mirrors readily satisfies these requirements.

In the linear regime, strong coupling may be treated theoretically based on the Jaynes-Cummings~\cite{jaynes1963} or Tavis-Cummings~\cite{tavis1968} models for the case of the field interacting with a single or multiple two-level systems, respectively. However, treatment using a classical radiation field with a complex molecular susceptibility can reproduce many of the features of collective strong coupling~\cite{zhu1990,mckillop2025}, and recent work has suggested the equivalence of cavity transmission in strong coupling with optical filtering by polaritons in the absence of a cavity~\cite{schwennicke2025}. The realm in which the classical treatment remains valid has gained renewed attention with the explosion of recent interest in molecular polaritonic systems for possible manipulation of chemical outcomes~\cite{hutchison2012,xiang2024,ebbesen2016,herrera2020,ribeiro2018}. An experimental question of interest is whether frequencies, transients and decays measure the same hybrid modes~\cite{brecha1995,mielke1997,bochmann2008,dominici2014,damari2019}. Rotational strong coupling (RSC) has recently been treated theoretically with an eye to quantum control of molecular orientation~\cite{fan2023}, and cavity-induced ringing of Rydberg atoms showed an early example of related effects in this wavelength regime~\cite{kaluzny1983,moi1983}, but to our knowledge no direct experimental observation of RSC has been reported.

Here we demonstrate collective strong coupling between pure molecular rotation and a tunable millimeter-wave Fabry--Pérot cavity. We use N$_2$O and OCS as two complementary tests of the same two-mode physics. For N$_2$O, we measure the cavity transmission in the frequency domain. The coupled spectrum shows two split modes that evolve as the gas pulse propagates. For OCS, we observe the polaritons in the ring-up and ring-down transients in the time domain. Together, these measurements reveal complementary frequency- and time-domain signatures of strong coupling on gas-phase pure rotational transitions, and highlight RSC as a new platform for investigation of polariton dynamics.

We performed independent millimeter-wave cavity experiments on N$_2$O and OCS, linear molecules with modest dipole moments of 0.161 D and 0.715 D, respectively. Although the instruments and measurement methods were different, both experiments coupled a tunable cavity mode to a selected pure rotational transition and probed the resulting linear response. The two cavities employed identical spherical mirrors formed from photoetched copper on machined HDPE substrates in a confocal geometry (see Supplemental Material (SM)~\cite{supp} for details). The cavity properties include free spectral range 738.4 MHz; mirror spacing $L = 20.3$ cm; finesse 483 (N$_2$O) and 527 (OCS); effective mirror reflectivity 0.994.

\begin{figure}
\includegraphics[width=\columnwidth]{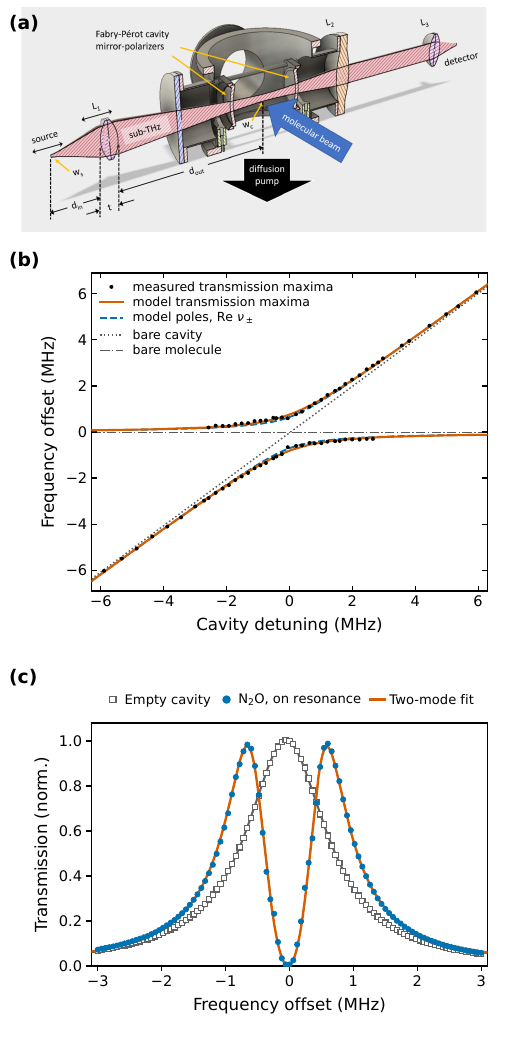}
\caption{(a) Experimental schematic. (b) Transmission maxima (points) versus cavity detuning for N$_2$O on the $N = 4 \leftarrow 3$ rotational transition at the peak of the gas pulse, with the transmission maxima (solid lines) and mode frequencies (dashed lines) of a global two-mode fit; dotted and dash-dotted lines mark the bare cavity and molecular frequencies. (c) Transmission spectra with the cavity on resonance before the gas pulse (empty cavity) and at its peak (with two-mode fit); $D = 1.24$ MHz.}
\label{fig:1}
\end{figure}

\textit{N$_2$O frequency-domain observation}---The initial experiments were performed at UNCG using the apparatus shown schematically in Fig.~\ref{fig:1}(a). In each experiment, a pulsed slit jet of neat N$_2$O at a stagnation pressure of 400 Torr was passed through the mm-wave beam waist of a tunable confocal Fabry--Pérot resonator, resulting in CW transient absorption signals on the detector. The strong-coupling dispersion spectrum of Fig.~\ref{fig:1}(b) was generated in a composite fashion from several time-averaged transient absorption spectra like Fig.~\ref{fig:1}(c) (see SM). For each cavity mirror spacing, the mm-wave power was optimized by translating the exit mirror and then the mm-waves were stepped through a range of probe frequencies around line center for the $N = 4 \leftarrow 3$ rotational transition at 100491.74 MHz. The cavity resonance was then stepped and the scan repeated. Each scan was normalized to the height of a Lorentzian fit to the cavity transmission measured before arrival of the gas pulse, and the cavity detuning was taken from the center of that fit. The transmission maxima from the resulting dispersion map (Fig.~\ref{fig:1}(b)) fall on two branches forming an avoided crossing near resonance. They follow the transmission maxima of a global two-mode fit (\emph{vide infra}) to the full map (solid lines), while the real parts of the fitted mode frequencies (dashed lines) lie inside them because the cavity loss is comparable to the coupling. Moving away from resonance, the molecule-dominated branch approaches zero frequency offset, while the cavity-dominated branch follows the cavity detuning. The branches exchange their molecular and cavity character as the cavity is tuned through resonance. Fig.~\ref{fig:1}(c) shows the transmission spectrum from this map with the cavity on the molecular resonance, together with the cavity spectrum recorded at the same setting before arrival of the gas pulse. Before the gas arrives the cavity shows a single peak 1.53 MHz FWHM. At the peak of the gas pulse this peak is split in two, with a transmission splitting $D = 1.24$ MHz, and the transmission at line center falls below 1\% of the empty-cavity peak. The splitting varies from scan to scan with the gas density.

The data in Fig.~\ref{fig:1}(c) were fitted using the classical Fabry--Pérot transmission expression~\cite{zhu1990} as well as the two-mode coupled oscillator approximation to it (see SM)~\cite{tanjisuzuki2011}. Both agree at the level of the fit in the figure. The detector signal, proportional to transmitted power, in the two-mode fit is given by
\begin{equation}
V(\nu) \approx B + A\left| \frac{\frac{\kappa_{c}}{2}\left( \frac{\gamma}{2} - i\Delta_{m} \right)}{\left( \frac{\kappa_{c}}{2} - i\Delta_{c} \right)\left( \frac{\gamma}{2} - i\Delta_{m} \right) + g^{2}} \right|^{2},
\label{eq:1}
\end{equation}
where $\kappa_{c}$ is the cavity linewidth, $\gamma$ is the molecular linewidth, $\Delta_{i}$ ($i = c, m$) are the detunings of the radiation from the cavity and molecular resonances, $A$ and $B$ are detector parameters and $g$ is the collective coupling of the molecules to the cavity. At zero cavity detuning, with both resonances at $\nu_{0}$, the complex mode frequencies are
\begin{equation}
{\tilde{\nu}}_{\pm} = \nu_{0} - i\frac{\kappa_{c} + \gamma}{4} \pm \sqrt{g^{2} - \frac{\left( \kappa_{c} - \gamma \right)^{2}}{16}},
\label{eq:2}
\end{equation}
and the linewidth is given by
\begin{equation}
\Gamma_{\pm} = \frac{\kappa_{c} + \gamma}{2}.
\label{eq:3}
\end{equation}
The fit to the on-resonance spectrum in Fig.~\ref{fig:1}(c) gives $\kappa_{c} = 1.53$ MHz (measured in the empty cavity before the gas pulse and held fixed in the fit), an effective molecular linewidth $\gamma = 19$ kHz, the lower and upper polariton peak widths 0.76 and 0.75 MHz, and the Rabi splitting $\Omega = 2g = 1.24$ MHz. The global fit to the full map gives $\kappa_{c} = 1.56$ MHz and $\Omega = 1.55$ MHz, and fits to the individual scans near resonance give $\Omega$ between 1.2 and 1.7 MHz, reflecting the scan-to-scan variation in gas density. The molecular transition is treated as a single oscillator. Including the calculated $^{14}$N hyperfine structure lowers the fitted $\Omega$ by about 2\% for Fig.~\ref{fig:1}(c) and by less than 0.5\% for the full map, and weak features near $\pm 0.24$ MHz are consistent with the hyperfine satellites (see SM). We distinguish the Rabi splitting from the observed peak separation in transmission, or pole separation in the fit to the time-dependence discussed below; the Rabi splitting, in general, may differ~\cite{savona1995}. Equation~(\ref{eq:3}) shows that when the molecular linewidth is much smaller than the cavity linewidth, the polariton peak widths are roughly half the latter as is nearly the case here. This follows from the nearly equal light--matter mixing near resonance~\cite{zhu1990,mckillop2025,canales2023}.

\begin{figure*}
\includegraphics[width=\textwidth]{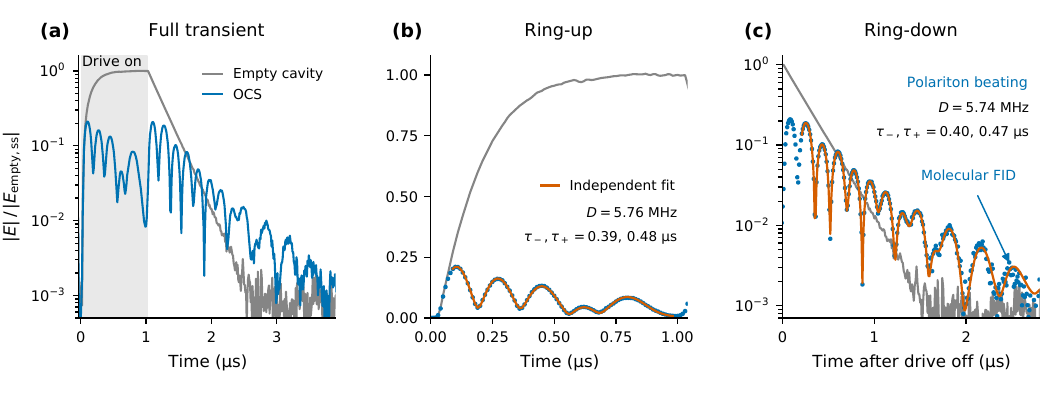}
\caption{Driven buildup and free decay of rotational polaritons. Heterodyne field magnitude near the OCS $J = 7 \leftarrow 6$ transition, with OCS (blue) and an empty-cavity reference (gray). All panels use the same normalization to the empty-cavity steady field. (a) Full transient; shading marks the $\sim$1 $\mu$s drive pulse. (b) Ring-up. (c) Ring-down after the drive is removed, showing polariton beating followed by the longer-lived uncoupled-molecule free-induction decay (FID). Orange curves in (b) and (c) are independent fits to the complex field.}
\label{fig:2}
\end{figure*}

\textit{OCS time-domain observation}---The Rabi splitting $\Omega$ is the rate of coherent energy exchange between the cavity field and the collective molecular polarization in the absence of loss. It is independent of the drive strength in the linear regime~\cite{zhu1990}. Here we observe this exchange directly in the time domain, as reported by Kaluzny \textit{et al.} for Rydberg atoms~\cite{kaluzny1983}. We recorded time domain spectra using the chirped-pulse instrument at MU~\cite{oldham2014,abeysekera2014} after installing the cavity mirrors and a pulsed free jet source; aside from the electronics and data acquisition described in the SM, the apparatus is similar to that in Fig.~\ref{fig:1}(a). Figure~\ref{fig:2} shows a representative time-domain cavity response following excitation on the OCS ($J = 7 \leftarrow 6$) transition at 85139.103 MHz. The cavity was driven by a 1 $\mu$s mm-wave pulse and then left to decay freely. The bare cavity shows a smooth driven response followed by a nearly single-exponential ring-down with a time constant $\tau_{c} = 227$ ns. With OCS present, at early times the ring-up response (Fig.~\ref{fig:2}(b)) resembles that of the empty cavity. However, after $\sim$50 ns, oscillations begin to appear and at $\sim$0.6 $\mu$s a sixty-fold suppression of the drive pulse results from the molecular response. The ring-down (Fig.~\ref{fig:2}(c)) shows similar oscillations that persist for several microseconds, clearly longer than the empty cavity decay. These oscillations arise from coherent beating between the upper- and lower-polariton (UP and LP) modes and those with the molecular free induction decay (FID), with a beat frequency set by the mode splitting. The prolonged lifetime reflects energy stored in the molecular polarization, both in the polaritons and in the coherence of the uncoupled molecules giving the FID.

The ring-up and subsequent ring-down signals were collected over varying time delays relative to the gas pulse, resulting in a sequence of time ``frames'' sampling different parts of the gas pulse. To extract the frequencies and lifetimes from the beat patterns, we fit each frame to a sum of damped sinusoids rather than Fourier transform the short time record (see SM for details). Figures~\ref{fig:2}(b) and \ref{fig:2}(c) also show the fits for this representative trace. The polariton splitting, 5.76 MHz for ring-up and 5.74 for ring-down, is determined to an uncertainty of a few kilohertz from each 10 $\mu$s frame, well below the Fourier resolution limit set by the record length. LP/UP field lifetimes are 388/483 ns during ring-up and 395/468 ns during ring-down, close to twice the bare-cavity lifetime as discussed above in relation to the linewidths. The ring-down resolves a longer FID with a 1.04 $\mu$s field decay. Results for samples spaced 10 $\mu$s apart over 500 $\mu$s of a single gas pulse are given in End Matter. The two polariton branches, the bare cavity mode, and the residual uncoupled-molecule signal are clearly separated.

\begin{figure*}
\includegraphics[width=\textwidth]{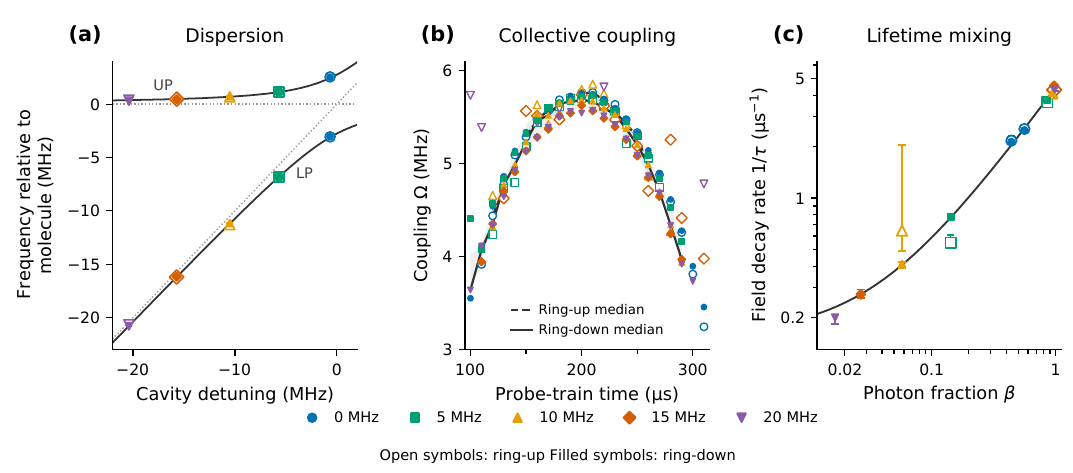}
\caption{Joint ring-up and ring-down checks from the cavity-detuning scan. (a) Branch frequencies from the two time segments follow the same avoided crossing; at the figure resolution the ring-up and ring-down points are superimposed. (b) The coupling strength obtained frame by frame follows the same gas-pulse envelope at all detunings. (c) Decay rates from both segments follow the photon-fraction mixing curve. Open symbols are ring-up results; filled symbols are ring-down results.}
\label{fig:3}
\end{figure*}

We then compared the extracted branch frequencies for cavity detuning from 0 to 20 MHz, giving the dispersion map in Fig.~\ref{fig:3}(a), analogous to that in Fig.~\ref{fig:1}(b). The ring-up and ring-down frequencies, fitted independently, give nearly identical avoided crossing curves. A two-mode fit to the ring-down frequencies and linewidths gives a tuning-axis scale $s = 0.995$ and a coupling strength $\Omega$ between 5.4 and 5.6 MHz at the five settings. The fitted scale agrees with the value obtained directly from the sum of the two branch frequencies, $s = 0.993 \pm 0.009$ (see SM). Next, we extract $\Omega$ through the gas pulse frame by frame at each cavity detuning. The ring-up and ring-down results follow the same $\Omega$ trend at all five detuning settings. The peak-to-peak spread between repeated measurements is 1.8\% for ring-up and 1.6\% for ring-down. Finally, we plot the decay rate of each resolved branch against its photon fraction in Fig.~\ref{fig:3}(c). Points obtained from the ring-up and ring-down parts follow the same two-mode mixing curve~\cite{canales2023,liu2017}. The two-mode fit gives $\kappa_c = 1.41$ MHz, in agreement with the bare-cavity linewidth measured directly, and a molecular linewidth $\gamma = 51$ kHz, corresponding to a lifetime $\tau_{m} = 6.3$ $\mu$s.

Because the ring-down is measured after the drive is removed, we use this ring-down value, $\gamma = 51$ kHz, as our best estimate of the homogeneous molecular linewidth. The agreement in Figs.~\ref{fig:3}(a) and \ref{fig:3}(b) provides a stronger comparison between the two-time windows, because we see the driven transient has no measurable effect on the extracted frequencies or splitting. Both windows therefore contain the same coupled-mode frequency information (see Supplemental Material, Secs. III and IV)~\cite{zhu1990,mielke1997}.

\begin{figure}
\includegraphics[width=\columnwidth]{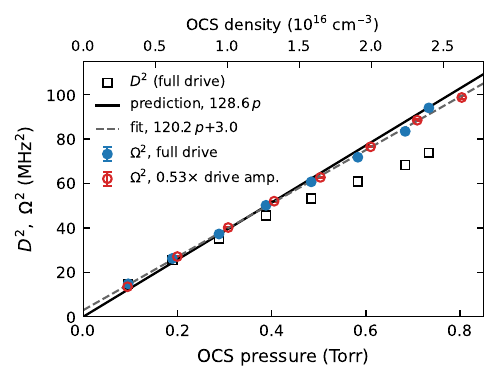}
\caption{Density dependence of collective rotational coupling in a room-temperature OCS fill. Open squares show $D^2$; filled and open circles show $\Omega^{2}$ from the two-mode fit for the two fill series. The black line is the uniform-filling prediction at 295.3 K. Error bars (within the symbols) span $\pm 1\sigma$ of block-bootstrap resamples of the 61 ring-down records at each pressure.}
\label{fig:4}
\end{figure}

As an independent absolute check of the collective coupling, we repeated the OCS measurement at room-temperature, filling the cavity (Fig.~\ref{fig:4}). Under these conditions, the molecular number density is determined directly from the measured pressure, and the cavity-mode filling factor is $\eta = 1$. We therefore predict the pressure dependence of $\Omega^{2}$ directly from the OCS transition dipole moment, thermal population difference, gas number density, and the natural $^{16}$O$^{12}$C$^{32}$S abundance and cavity parameters, without fitting an adjustable scale factor. After applying the pointwise damping correction inferred from the measured LP and UP lifetimes, a fit to all pressure measurements gives a slope of $120.2 \pm 1.2$ MHz$^2$/Torr, compared with the parameter-free prediction of 128.6 MHz$^2$/Torr. The measured-to-predicted ratio is therefore $0.935 \pm 0.009$, so the measured collective coupling agrees with the prediction to within 7\%. The data comprise sixteen fills in two series, recorded at full drive amplitude and at 0.53 of it; the two series give slopes equal to within 0.1\%, which excludes saturation of the transition as the origin of the residual difference.

We have shown two examples of collective strong coupling of pure rotational transitions to mm-wave radiation in Fabry--Pérot cavities. For N$_2$O recorded in transmission, the behavior is well described by a classical treatment of the radiation field, and the two-mode fit gives a Rabi splitting of 1.24 MHz for a cavity linewidth of 1.53 MHz. For OCS in the time domain, the ring-up and ring-down show polariton beating and, after the drive is removed, interference with a longer-lived free-induction decay attributed to uncoupled molecules. The fits give a Rabi splitting of 5.57 MHz and a homogeneous molecular linewidth of 51 kHz, with consistent dispersion, coupling, and decay rates for cavity detunings up to 20 MHz. For room-temperature OCS, the pressure dependence of the Rabi splitting agrees with the two-mode model with no scaling adjustment.

\begin{acknowledgments}
This work was supported by AFOSR (to AGS) under award number FA9550-24-1-0199. AGS thanks K. Brorsen for helpful discussions.

Generative AI tools (including Claude, Anthropic; Astra, ChatGPT) were used to assist with analysis code, consistency checks of the analysis, and editing of the text. All results were reviewed and verified by the authors, who take full responsibility for the content.
\end{acknowledgments}

\textit{Data availability}---The data supporting the results presented, along with the analysis scripts, are available at Zenodo at DOI:10.5281/zenodo.25698327

\nocite{kogelnik1966,goldsmith1998,duffy2005,thawoos2023,pickett1998,hua1990,golub1973,schwarz1978,campbell1981,fan2003,rife1974,casleton1975,houdre1996}
\bibliography{refs}

\onecolumngrid
\begin{center}\textbf{End Matter}\end{center}
\twocolumngrid

\begin{figure*}
\includegraphics[width=0.8\textwidth]{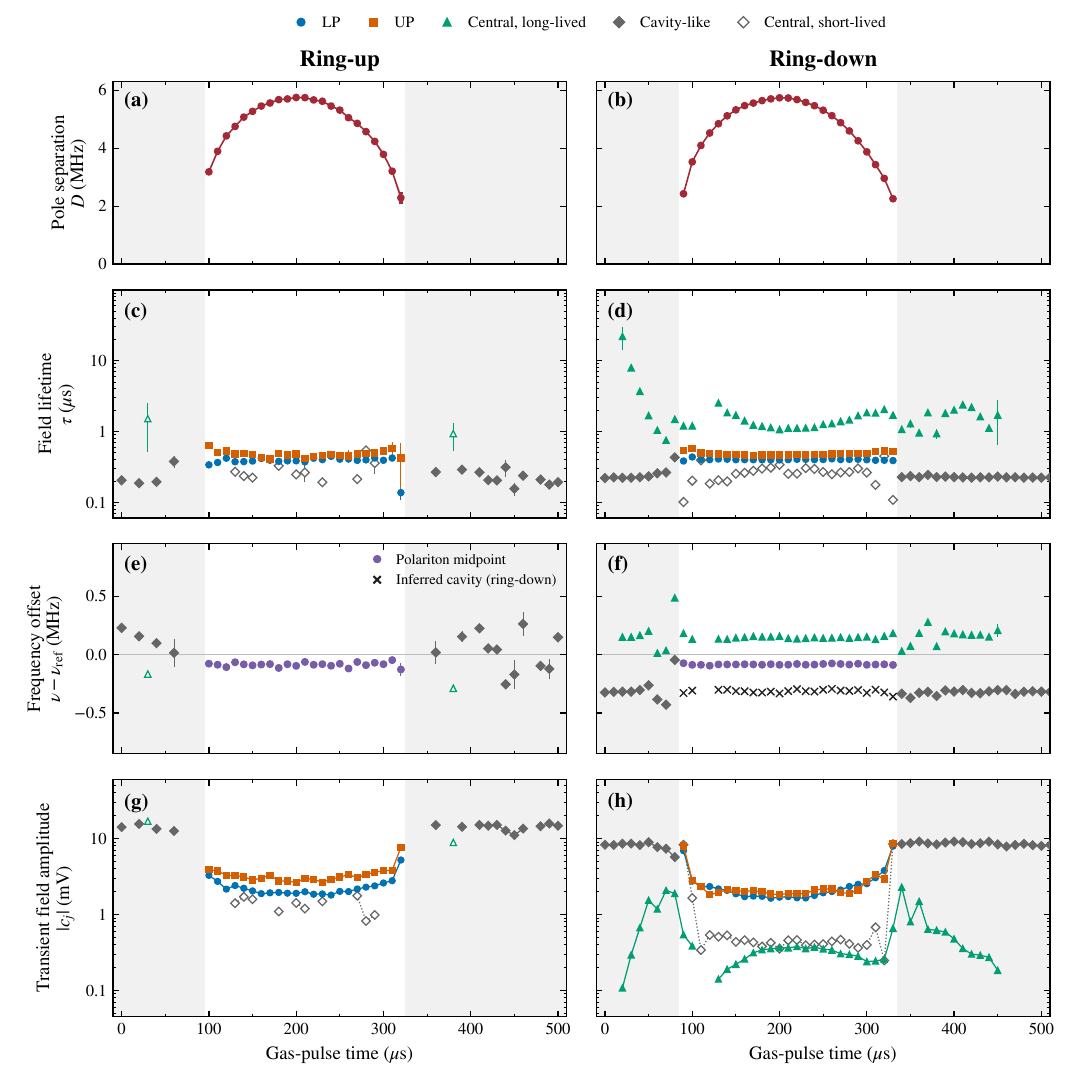}
\caption{Independent ring-up (left) and ring-down (right) fits across an OCS gas pulse. Rows show (a,b) the fitted pole separation $D = \nu_{\mathrm{UP}} - \nu_{\mathrm{LP}}$; (c,d) field-amplitude lifetimes; (e,f) frequency offsets from $\nu_{\mathrm{ref}} = 85139.1034$ MHz; and (g,h) transient field amplitudes. Gray shading marks times outside each accepted fit interval. Error bars are one-standard-error estimates; the red band shows the range of accepted separations from alternative fit windows. Green triangles denote long-lived central components: the persistent ring-down contribution is assigned to molecular FID, whereas the isolated open ring-up symbols are not assigned. Open gray diamonds denote additional short-lived central components. In (f), the inferred cavity frequency is $\nu_{\mathrm{UP}} + \nu_{\mathrm{LP}} - \nu_{\mathrm{FID}}$. Amplitudes refer to the beginning of each fitting window: 0.09 $\mu$s for ring-up and 1.22 $\mu$s for ring-down (0.205 $\mu$s after drive turn-off). The fitted undamped drive term is not shown. Unconstrained components are omitted. Gas-pulse time is frame number multiplied by the 10 $\mu$s frame spacing; connecting lines guide the eye.}
\label{fig:5}
\end{figure*}

\textit{Appendix: Fits through the gas pulse}---Figure~\ref{fig:5} shows the independent ring-up and ring-down fits for frames spaced 10 $\mu$s apart over 500 $\mu$s of a single OCS gas pulse.

\end{document}


\title{Supplemental Material: Rotational Strong Coupling of Gas-Phase Molecules}

\newcommand{\MUaffil}{Department of Chemistry, University of Missouri, Columbia, Missouri 65211, USA}
\newcommand{\UNCGaffil}{Department of Chemistry \& Biochemistry, University of North Carolina at Greensboro, Greensboro, North Carolina 27412, USA}

\author{Yanan Liu}
\affiliation{\MUaffil}
\author{Abbas Behzadfar}
\affiliation{\MUaffil}
\author{Himari Eriguchi}
\affiliation{\UNCGaffil}
\author{Leemol Roy}
\affiliation{\UNCGaffil}
\author{Jibin Sudha Sobhanakumar}
\affiliation{\UNCGaffil}
\author{Arthur G. Suits}
\email{Contact author: suitsa@missouri.edu}
\affiliation{\MUaffil}
\author{Liam M. Duffy}
\email{Contact author: lmduffy@uncg.edu}
\affiliation{\UNCGaffil}

\date{\today}

\maketitle
\suppressfloats[t] 

\section{Experimental setup}
\label{sec:setup}

\begin{figure}[htb]
\includegraphics[width=\textwidth]{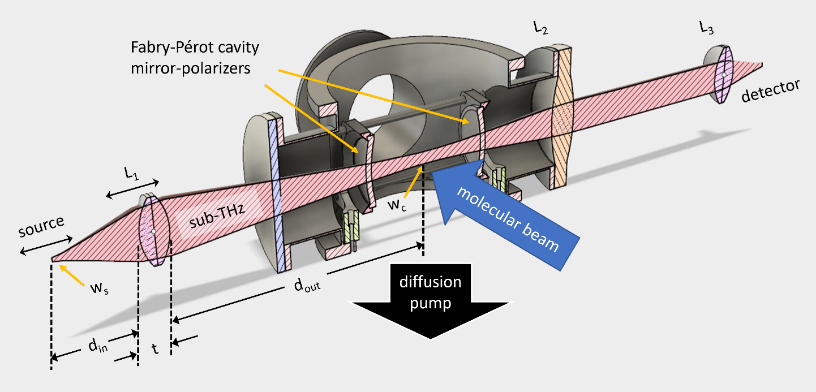}
\caption{N$_{2}$O frequency-domain experimental setup. An unskimmed pulsed supersonic slit jet crosses the TEM$_{00}$ mm-wave beam waist at the center of a pass-through confocal Fabry--Pérot cavity. Lens L$_{1}$ matches the feedhorn field to the cavity mode. Lenses L$_{2}$ and L$_{3}$ relay the transmitted field to a feedhorn and the zero-bias diode detector. The distances $d_{\mathrm{in}}$ and $d_{\mathrm{out}}$ are measured from the front and back surfaces of L$_{1}$, respectively.}
\label{fig:S1}
\end{figure}

The N$_{2}$O frequency-domain measurements used the pass-through confocal sub-THz cavity-enhanced absorption setup shown in Fig.~\ref{fig:S1}. An unskimmed pulsed supersonic slit jet (150 $\mu$m wide; 1.2 cm long; 400 Torr stagnation pressure), originated about 9 cm from the radiation axis, crossed the center of the cavity. The molecules therefore passed through the fundamental TEM$_{00}$ waist, which limited Doppler broadening and improved the overlap between the molecular beam and the radiation. Removing the two cavity mirrors left the same quasi-optical path, allowing cavity-enhanced and single-pass spectra to be compared.

Here we describe mirror fabrication in brief; details will be reported in a future publication. To make the concave wire-grid polarizers, we etched thin line structures from copper adhered to the concave inner surface of plastic mirror blanks. The blanks, which were made from High-Density Polyethylene, HDPE, were machined so that the inside (concave) and outside (convex) faces were concentric to help prevent the blanks from acting as lenses. This means that the beam waist with and without the cavity mirrors is largely the same, allowing for easy comparison with single-pass experiments. Commercial copper tape (60 $\mu$m thick; Tape Masters brand) was applied to the inside concave surface of the plastic. Surface roughness, though present, was small relative to the wavelength. The copper was photoetched to produce parallel wire pattern 300 $\mu$m wide, centered 500 $\mu$m apart. When the wires are oriented parallel to the linearly polarized mm-wave electric field, the wires serve to reflect most of the radiation, with a small, fixed percentage leaking through into the cavity and building up.

For a symmetric confocal cavity, the mirror separation $\ell$ equals the mirror radius of curvature $R$, and the waist radius of the fundamental mode is~\cite{kogelnik1966}

\[w_{c} = \sqrt{\frac{c\ell}{2\pi\nu_{\mathrm{ba}}}}.\]

The 10.16 cm (4 in) diameter mirrors had $R = 20.32$ cm (8 in), which gives $w_c = 9.82$ mm at the $N = 4 \leftarrow 3$ rotational line, $\nu_{\mathrm{ba}} = 100491.74$ MHz. The field from the feedhorn was mode matched to the cavity with lens L$_1$. Its position was calculated with Gaussian-beam ABCD matrices~\cite{kogelnik1966,goldsmith1998}. L$_{1}$ consisted of two back-to-back 4 in. diameter planoconvex PTFE lenses (Thorlabs LAT200) with $n = 1.43$, $R_1 = -8.6$ cm, $R_2 = +8.6$ cm, and a total thickness of 4.52 cm. These values give a combined thin-lens focal length of 10.0 cm and a thick-lens effective focal length of 10.86 cm.

The radiation was provided by a 75--110 GHz W-band mm-wave source module (Model: HP 83558A) driven by a microwave synthesizer (0.01--20 GHz; Model: HP 83623B). At 100491.74 MHz, the calculated source waist to L$_{1}$ front surface distance was $d_{\mathrm{in}} = 12.33$ cm, and the L$_{1}$ back surface to cavity waist distance was $d_{\mathrm{out}} = 43.08$ cm. Including the lens thickness, the source waist to cavity waist distance was 59.93 cm and the source feedhorn waist radius of 3.01 mm started 13.8 mm inside the horn aperture. After the cavity, lenses L$_{2}$ and L$_{3}$ relayed the transmitted field into W-band scalar feedhorn attached to a zero-bias diode detector (Virginia Diodes Inc. model: WR10ZBD) with a quoted responsivity of about 4000 V/W at 100 GHz. Power levels in Figure 1b and 1c were adjusted to account for detector saturation. The diode signals were typically amplified 50$\times$ with a preamplifier (Stanford Research Systems model: SR 560) before being recorded on a digital storage oscilloscope. The combined detector and preamp bandwidth of about 1 MHz was more than sufficient to follow the approximately 500-$\mu$s-long gas pulse, but not fast enough for cavity-ringdown measurements. The transient absorption time traces were then acquired and downloaded from the oscilloscope and averaged on the computer. Low-frequency noise appears as a baseline offset during each gas pulse and was simply removed through averaging and subtraction. Further technical details of the setup may be found in Ref.~\cite{duffy2005}.

When the transient absorption time traces at different CW mm-wave frequencies are stacked next to each other, the time evolution of the composite frequency domain spectrum can be visualized (not shown) as the molecular beam pulses through the mm-wave beam waist. The frequency domain signals in this letter were acquired by averaging the detector signal over a window of time corresponding to the densest gas flow. Figure 1c depicts this time-averaged composite frequency domain spectrum when the cavity and molecular resonances coincide and the gas is at maximum flow (solid points); this clearly shows the upper and lower polaritons. It also shows the cavity power spectrum before the molecules arrive (open points).

The dispersion spectrum depicted in Figure 1b was constructed by stacking together several plots like the one in Figure 1c but at different cavity mirror separations in a stepwise sequence as follows. First, the desired cavity center frequency was set, and the synthesizer was swept through the cavity resonance without the molecules present. The transmitted power was monitored and manually optimized in real time on an oscilloscope by moving the exit cavity mirror with a piezo linear actuator (Newport Model: Tiny Picomotor$^{\mathrm{TM}}$). The minimum actuator step size of $\sim$30 nm corresponds to 15 kHz for a 20 cm mirror separation. Once set, the cavity length was left un-stabilized until the next cavity center frequency; each cavity setting and frequency-domain spectrum like Figure 1c typically took 10--15 minutes to acquire. The cavity showed little thermal drift over these time scales. To correct for occasional residual drift, the cavity power spectrum recorded before arrival of the molecules at each setting was fitted with a Lorentzian. The cavity detuning assigned to each scan was taken from the center of this fit relative to line center, and each scan was normalized to its height, which also corrects for slow changes in the source power. Lorentzian fits to these spectra give an empty-cavity linewidth of $1.56 \pm 0.03$ MHz (mean and standard deviation over the 43 cavity settings) and 1.53 MHz at the setting used for Fig. 1c.

A separate cavity-free spectrum of the $N = 4 \leftarrow 3$ transition, recorded at a stagnation pressure of 300 Torr, is shown in Fig.~\ref{fig:S3}(a). Most of the nuclear quadrupole hyperfine components are unresolved and fall within about 150 kHz of the catalogued frequency of 100491.74 MHz; two weak satellite groups are resolved on either side of the main peak. The hyperfine structure is not included in the two-mode fits of the Letter. Its influence on the cavity transmission and on the extracted collective coupling is examined in Sec.~\ref{sec:hf}.

\begin{figure}[tb]
\includegraphics[width=\textwidth]{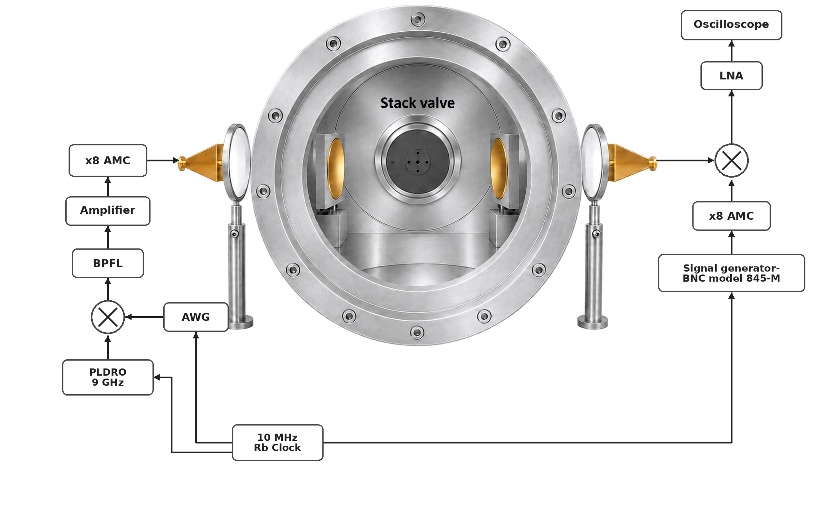}
\caption{OCS Time-domain experimental setup.}
\label{fig:S2}
\end{figure}

The OCS measurements used a modified version of our previous CPUF setup (Fig.~\ref{fig:S2}). The original setup is described in earlier papers~\cite{oldham2014,abeysekera2014,thawoos2023}. In this work, we installed an 8-inch confocal Fabry--Pérot cavity nearly identical to that in the N$_{2}$O study. The cavity length was similarly manipulated using a piezo translator and kept fixed during acquisition. Its empty-cavity linewidth was $\kappa_c = 1.402$~MHz. A pulsed free jet of pure OCS replaced the uniform gas flow. The jet crossed the cavity mode about 50 mm downstream from a 2 mm nozzle. We measured the ($J = 7 \leftarrow 6$) transition at 85.139 GHz. A 1 $\mu$s millimeter-wave pulse at a fixed frequency on the molecular line excited the molecular coherence, and the emitted field was recorded by heterodyne detection.

Time-resolved detection was performed using a chirped-pulse millimeter-wave (CP-mmW) spectrometer. Gas pulses were supplied by a home-built, high-throughput piezoelectric stack valve, typically operated at a repetition rate of 3 Hz with a pulse duration of 500 $\mu$s. The gas expanded through the nozzle into the chamber, intersecting the millimeter wave beam passing through the cavity. Two turbomolecular pumps maintained the chamber pressure at approximately $10^{-5}$ Torr, providing the low-pressure conditions required for the expansion.

The spectrometer was configured to generate rotational excitation frequencies spanning 80--90 GHz. The output of an arbitrary waveform generator (Tektronix AWG7082C) was mixed with an 8 GHz signal from a frequency synthesizer (SignalCore SC5511B) using a double-balanced mixer (Marki M10418LC). The resulting signal was passed through a bandpass filter selected for the desired frequency band and amplified before entering an active frequency multiplier chain (QuinnStar Technology QMM-751020080). This chain multiplied the input frequency by a factor of eight, producing radiation in the 80--90 GHz range. A standard gain horn antenna emitted radiation, which was focused by a convex PTFE lens with a focal length of 150 mm (Thorlabs). The lens directed the beam through the cavity perpendicular to the expanding gas flow. Molecular signals were collected by a receiving horn on the opposite side of the flow and down-converted using a Millitech MXP-12-RFSL mixer. The local oscillator signal for down-conversion was generated by a low noise microwave synthesizer (BNC 845-M) and subsequently multiplied by eight using an active multiplier chain (Millitech AMC-12-RFH0A). The down-converted signal was recorded with a high-speed oscilloscope (Tektronix DPO70804C), enabling real time averaging and visualization. All microwave components were phase locked to a common 10 MHz rubidium clock to maintain coherence. The reference rotational frequencies were taken from the JPL molecular spectroscopy catalog~\cite{pickett1998}.

\section{Derivation of the two-mode transmission expression}
\label{sec:twomode}

We can relate the two-mode fit in the paper to the classical Fabry--Pérot transmission of a dilute molecular medium~\cite{tanjisuzuki2011,mckillop2025,zhu1990} in the high-finesse, single-cavity-mode limit close to the molecular resonance. The derivation below follows the classical Fabry--Pérot (linear-dispersion) treatment of Refs.~\cite{mckillop2025,zhu1990}. Ref.~\cite{tanjisuzuki2011} starts from the field scattered by the atoms and a round-trip self-consistency condition, but reproduces the same two-mode expression. All frequencies, detunings, coupling strengths and linewidths below are ordinary frequencies in MHz; linewidths are intensity FWHM.

For identical mirrors with intensity reflectivity $R$ and intensity transmission $T$ (so that the field passes each mirror with amplitude $\sqrt{T}$),

\begin{equation}
\frac{I_{T}}{I_{0}} = \frac{T^{2}e^{- a}}{1 + R^{2}e^{- 2a} - 2Re^{- a}\cos\theta}
\label{eq:S1}
\end{equation}
Writing the effective complex index as $\tilde{n}(\nu) = n(\nu) + i n''(\nu)$, the single-pass intensity optical depth $a$ and round-trip phase $\theta$ relative to the selected cavity resonance are

\begin{equation}
a = \frac{4\pi\nu Ln''}{c},\qquad \theta = \frac{2\pi\Delta_{c}}{\mathrm{FSR}} + \frac{4\pi\nu L(n - 1)}{c}
\label{eq:S2}
\end{equation}
Here $\Delta_c = \nu - \nu_c$, $\mathrm{FSR} = c/(2L)$, the nonresonant index is unity and $L$ is in meters and $c$ in m\,$\mu$s$^{-1}$. For a partially filled cavity, $L(\tilde{n} - 1)$ represents the path-integrated index increment. A single dilute-gas Lorentz resonance gives

\begin{equation}
L\left( \tilde{n} - 1 \right) = \frac{F}{{\nu_{m}}^{2} - \nu^{2} - i\gamma\nu} \approx - \frac{F}{2\nu_{m}\left( \Delta_{m} + i\frac{\gamma}{2} \right)}
\label{eq:S3}
\end{equation}
$F$ is the column oscillator strength (m MHz$^{2}$), $\Delta_m = \nu - \nu_m$, and $\gamma$ is the molecular linewidth. The approximation uses $|\Delta_m|, \gamma \ll \nu_m$. Combining phase and absorption into $\Phi = \theta + ia$ and taking $\nu \approx \nu_m$ in the slowly varying prefactor yields

\begin{equation}
\Phi \approx \frac{2\pi}{\mathrm{FSR}}\left( \Delta_{c} - \frac{g^{2}}{\Delta_{m} + i\frac{\gamma}{2}} \right),\qquad g^{2} \equiv \frac{F}{2L}
\label{eq:S4}
\end{equation}
Equation~(\ref{eq:S1}) is the modulus squared of the transmitted field amplitude, $E_T/E_0 = T e^{i\Phi/2}/(1 - R e^{i\Phi})$. Let $\ell = -\ln R$ and define the empty-cavity pole width $\kappa_c = \mathrm{FSR}\,\ell/\pi$, equal to its intensity FWHM in the high-finesse limit. Normalize the field to its empty-cavity resonant value; then $h = \sinh(\ell/2)/\sinh[(\ell - i\Phi)/2]$. Expanding sinh for small round-trip loss and phase gives

\begin{equation}
h \approx \frac{\ell}{\ell - i\Phi} \approx \frac{\frac{\kappa_{c}}{2}}{\frac{\kappa_{c}}{2} - i\Delta_{c} + \frac{g^{2}}{\frac{\gamma}{2} - i\Delta_{m}}}
\label{eq:S5}
\end{equation}
Multiplying numerator and denominator by $\gamma/2 - i\Delta_m$ and taking the modulus squared gives the two-mode transmission used for the fit, with signal scale $A$ and background $B$:

\begin{equation}
V(\nu) = B + A\left| \frac{\frac{\kappa_{c}}{2}\left( \frac{\gamma}{2} - i\Delta_{m} \right)}{\left( \frac{\kappa_{c}}{2} - i\Delta_{c} \right)\left( \frac{\gamma}{2} - i\Delta_{m} \right) + g^{2}} \right|^{2}
\label{eq:S6}
\end{equation}
Thus, the fitted collective splitting parameter is $\Omega = 2g = 2\sqrt{F/(2L)}$, in MHz. It is the lossless resonant splitting scale; finite loss and detuning can shift the maxima of the measured spectrum. Setting $g = 0$ recovers the empty-cavity Lorentzian.

\section{Time-domain analysis}
\label{sec:td}

The measurements were performed near the OCS $J = 7 \leftarrow 6$ rotational transition at $\nu_{m} = 85139.1034~\mathrm{MHz}$. The cavity was driven by a $1~\mu\mathrm{s}$ millimeter-wave single frequency pulse. The calibrated drive-off time was $t_{\mathrm{off}} = 1.026~\mu\mathrm{s}$. Consecutive phase-coherent FastFrame records were separated by $10~\mu\mathrm{s}$. The gas-pulse time in Figs. 3 and 5 of the main text is therefore the frame number multiplied by $10~\mu\mathrm{s}$. The microwave drive remained centered on the molecular line.

Each ring-down frame was converted to a complex analytic signal and fitted directly in the time domain:

\begin{equation}
s_{\mathrm{RD}}(t) = c_{0} + \sum_{j = 1}^{N}c_{j}e^{- \left\lbrack \pi\Gamma_{j} + i2\pi\left( \nu_{j} - \nu_{\mathrm{ref}} \right) \right\rbrack\left( t - t_{\mathrm{off}} \right)},\qquad t \geq t_{\mathrm{off}}
\label{eq:S7}
\end{equation}
Here $c_{j} = A_{j}\exp\left( i\phi_{j} \right)$ is the complex field amplitude at $t = t_{\mathrm{off}}$, $\nu_{j}$ is the fitted mode frequency, and $\Gamma_{j}$ is the full width at half maximum (FWHM) of the corresponding Lorentzian power spectrum, expressed in MHz, with time in $\mu$s. The corresponding field-amplitude lifetime is $\tau_{j} = 1/(\pi\Gamma_{j})$. The resolved components can include the lower polariton (LP), upper polariton (UP), a cavity-like branch, a molecule-like branch, the bare cavity, and a residual molecular free-induction decay (FID). Initial values were obtained using the matrix-pencil method~\cite{hua1990}. The parameters were then refined by variable projection~\cite{golub1973}, and the number of components was selected using the Bayesian information criterion~\cite{schwarz1978}. The maximum model order was $N \le 4$, corresponding to the components enumerated above that can coexist in a single record (the two polaritons, a near-line molecular component, and one transverse-mode or residual component). This cap was shown to be non-limiting: allowing $N \le 6$ did not change the selected order or the polariton frequencies and lifetimes for any record examined (on-resonance and detuned jet frames and the static fills), the criterion selecting $N = 4$ in each case with the additional components rejected by a change in BIC of less than 6. Each fitted component was further screened for convergence, a usable covariance, a signal-to-noise ratio of at least 5, and parameters away from the search bounds; components failing the screen were retained in the stored tables but excluded from all subsequent analysis.

Mode assignments used frequency, lifetime, amplitude, and continuity from one frame to the next. A cavity-like branch approaches the bare-cavity frequency and has a short lifetime. A molecule-like branch approaches the molecular line and has a longer lifetime. The coupled molecule-like branch remains shifted from the bare molecular frequency by level repulsion. The uncoupled FID remains close to the bare molecular line and does not follow the avoided crossing.

During ring-up, the field is still driven. For mode $j$,

\begin{equation}
\frac{da_{j}}{dt} = - \left\lbrack \pi\Gamma_{j} + i2\pi\left( \nu_{j} - \nu_{\mathrm{ref}} \right) \right\rbrack a_{j} + \eta_{j}E_{\mathrm{in}}(t),\qquad t < t_{\mathrm{off}}
\label{eq:S8}
\end{equation}
where $a_{j}(t)$ is the complex field amplitude of mode $j$, $E_{\mathrm{in}}(t)$ is the complex drive envelope in the same rotating frame; for the fixed-frequency drive used here it is a constant amplitude gated on for the pulse duration, and $\eta_{j}$ is the coupling of the drive to that mode. The response contains a forced term and a transient at the eigenfrequency~\cite{campbell1981,fan2003}. The sudden turn-on is spectrally broad and launches a transient in each mode with the amplitude required for the total field to start from zero; the two polariton transients then interfere with each other and with the driven term, producing beating even before the drive is turned off. After drive-off, only the freely decaying terms in Eq.~(\ref{eq:S7}) remain. The ring-up and ring-down windows were fitted independently. Ring-up frequencies provide an independent test of the eigenfrequencies, while ring-down gives the more direct free-decay lifetimes.

Parametric time-domain estimation can determine the frequency of a model-consistent sinusoidal component with an uncertainty much smaller than the Fourier-bin spacing~\cite{hua1990,rife1974}. The typical statistical uncertainty of a resolved branch was a few kilohertz per frame.

The fixed-frequency step drive implies an internal consistency check on the ring-up fits. Because the intracavity field starts from zero at the drive turn-on, the transient launched in each mode must cancel the driven term at that instant. The full fitted ring-up model, the drive tone plus all damped components, extrapolated backward in time should therefore pass through zero total field at a common time. Applying this test to the accepted ring-up fits across the gas pulse, the extrapolated field magnitude reaches a minimum, with a median of 4\% of the summed component amplitudes, at a common time of +$32 \pm 4$ ns on the recorded time axis, consistent with the expected drive turn-on delay. The emergence of this consistent time across independently fitted frames supports both the fit model and the step-response interpretation of the ring-up transients.

\subsection{Two-mode model and decay convention}

The time-domain response is governed by the same two-mode model derived in Sec.~\ref{sec:twomode}. The collective coupling $g$ and the lossless resonant splitting $\Omega$ are related by $\Omega = 2g$, so the off-diagonal matrix elements are $g = \Omega/2$. The complex eigenfrequencies are the poles of the transmission amplitude in Sec.~\ref{sec:twomode}. Writing $\tilde{\nu}_{j} = \nu_{j} - i\Gamma_{j}/2$, each mode evolves as $e^{- i2\pi{\tilde{\nu}}_{j}t} = e^{- \pi\Gamma_{j}t}e^{- i2\pi\nu_{j}t}$. The fitted field-amplitude lifetime is therefore $\tau_{j} = 1/(\pi\Gamma_{j})$, with ordinary frequencies and linewidths in MHz and time in $\mu$s. Ring-up and ring-down probe the same poles, with amplitudes and phases determined by the driving field and initial conditions.

The cavity and collective molecular excitation are described by the standard two-mode non-Hermitian model~\cite{fan2003,savona1995}:

\begin{equation}
\mathbf{M} = \begin{pmatrix}
\nu_{c} - i\kappa_{c}/2 & \Omega/2 \\
\Omega/2 & \nu_{m} - i\gamma/2
\end{pmatrix}
\label{eq:S9}
\end{equation}
The quantities $\kappa_{c}$ and $\gamma$ are the uncoupled cavity and molecular intensity FWHM linewidths in MHz, and $\Omega$ is the lossless resonant splitting defined in Sec.~\ref{sec:twomode}. With the time dependence $e^{- i2\pi\tilde{\nu}t}$, the complex eigenfrequencies are

\begin{equation}
{\tilde{\nu}}_{\pm} = \frac{{\tilde{\nu}}_{c} + {\tilde{\nu}}_{m}}{2} \pm \frac{1}{2}\sqrt{\left( {\tilde{\nu}}_{c} - {\tilde{\nu}}_{m} \right)^{2} + \Omega^{2}}
\label{eq:S10}
\end{equation}
where ${\tilde{\nu}}_{c} = \nu_{c} - i\kappa_{c}/2$ and ${\tilde{\nu}}_{m} = \nu_{m} - i\gamma/2$. The cavity--molecule detuning is

\begin{equation}
\Delta = \nu_{m} - \nu_{c}
\label{eq:S11}
\end{equation}
Neglecting damping-induced frequency shifts, the real branch positions are approximately

\begin{equation}
\nu_{\pm} \simeq \frac{\nu_{c} + \nu_{m}}{2} \pm \frac{1}{2}\sqrt{\Delta^{2} + \Omega^{2}}
\label{eq:S12}
\end{equation}
In the same approximation, the cavity photon fractions are

\begin{equation}
\beta_{+} = \frac{1}{2}\left( 1 - \frac{\Delta}{\sqrt{\Delta^{2} + \Omega^{2}}} \right),\quad\quad\beta_{-} = \frac{1}{2}\left( 1 + \frac{\Delta}{\sqrt{\Delta^{2} + \Omega^{2}}} \right).
\label{eq:S13}
\end{equation}
For $\Delta > 0$, the upper branch becomes molecule-like and $\beta_{+} \rightarrow 0$, while the lower branch becomes cavity-like and $\beta_{-} \rightarrow 1$. The opposite assignment holds for $\Delta < 0$.

The time-domain fits return field-amplitude lifetimes. A mode with FWHM $\Gamma_{j}$ decays as $\exp\left( - \pi\Gamma_{j}t \right)$, so

\begin{equation}
\tau_{j} = \frac{1}{\pi\Gamma_{j}}
\label{eq:S14}
\end{equation}
This field-lifetime convention is used throughout. An intensity lifetime would be smaller by a factor of two. To first order in the losses, the linewidth of a hybrid branch is given by the photon- and molecule-fraction-weighted loss rates~\cite{canales2023}

\begin{equation}
\Gamma_{j} \simeq \beta_{j}\kappa_{c} + \left( 1 - \beta_{j} \right)\gamma,\quad\quad\frac{1}{\tau_{j}} \simeq \pi\left\lbrack \beta_{j}\kappa_{c} + \left( 1 - \beta_{j} \right)\gamma \right\rbrack.
\label{eq:S15}
\end{equation}

\section{Detuning calibration and extraction of the coupling}
\label{sec:detuning}

All fitted frequencies in this and the following sections are expressed in the down-converted frame of Sec.~\ref{sec:td}; in this frame the molecular reference lies at 0.1756 MHz. In Fig. 3(a), the cavity detuning is defined as $\delta_{c} = \nu_{c} - \nu_{m}$, where $\nu_{c}$ and $\nu_{m}$ are the bare cavity and molecular frequencies, respectively. Whenever both polariton branches are resolved, the trace of the two-mode matrix gives $\nu_{+} + \nu_{-} = \nu_{c} + \nu_{m}$. The bare cavity position and cavity--molecule detuning can therefore be obtained directly from the fitted branch frequencies. The ring-down frequencies give a tuning-axis scale $s = 0.993 \pm 0.009$.

For each accepted pair of fitted real-pole frequencies $\nu_{+}$ and $\nu_{-}$, we define the pole separation and the cavity--molecule detuning as

\begin{equation}
D = \nu_{+} - \nu_{-},\qquad \delta_{c} = \nu_{c} - \nu_{m} = \nu_{-} + \nu_{+} - 2\nu_{m}.
\label{eq:S16}
\end{equation}

The detuning $\delta_{c} = \nu_{c} - \nu_{m}$ used here is the negative of the convention $\Delta = \nu_{m} - \nu_{c}$ introduced in Eq.~(\ref{eq:S11}).

For the non-Hermitian two-mode matrix in Eq.~(\ref{eq:S9}), the real-pole separation depends on both the coupling and the difference between the cavity and molecular linewidths. Inverting the complex eigenvalue expression gives

\begin{equation}
\Omega^{2} = \left( D^{2} - \delta_{c}^{2} \right)\left\lbrack 1 + \frac{\left( \kappa_{c} - \gamma \right)^{2}}{4D^{2}} \right\rbrack.
\label{eq:S17}
\end{equation}

Here $\kappa_{c}$ and $\gamma$ are the uncoupled cavity and molecular intensity FWHM linewidths, respectively, and all frequencies are expressed in MHz. The common reference values used for Fig. 3 are

\begin{equation}
\nu_{m} = 0.1756~\mathrm{MHz},\quad \kappa_{c} = 1.4120~\mathrm{MHz},\quad \gamma = 0.05055~\mathrm{MHz},
\label{eq:S18}
\end{equation}

where $\nu_{m}$ is measured relative to the downconversion origin. These values come from a fit of the complex eigenvalues of Eq.~(\ref{eq:S9}) to the ring-down branch frequencies and linewidths of frames 15--25 at the five cavity settings, with a separate coupling at each setting. The fit also gives a tuning-axis scale of $0.9949 \pm 0.0007$ and $\Omega = 5.57$, 5.61, 5.55, 5.39, and 5.42 MHz at nominal offsets of 0, 5, 10, 15, and 20 MHz, each with an uncertainty of 0.07 to 0.09 MHz (bootstrap standard deviations).

Equation~(\ref{eq:S17}) was applied separately to the accepted ring-up and ring-down frequency pairs. Thus, the coupling extracted from either time window depends only on the two branch frequencies fitted in that window and on the common values of $\nu_{m}$, $\kappa_{c}$, and $\gamma$.

At large detuning, $D^{2}$ and $\delta_{c}^{2}$ become similar, making the inferred coupling sensitive to small frequency errors. A frequency pair was retained only when both components came from a converged fit, remained away from the parameter bounds, had sufficient field amplitude relative to the residual, and had a conditional frequency uncertainty below $0.15~\mathrm{MHz}$. Coupling estimates were additionally required to have a conditional relative uncertainty below $15\%$, to be accepted in at least two tested fit windows, and to vary by less than $20\%$ across the accepted windows. These criteria were applied independently to the ring-up and ring-down results.

The covariance of the fitted branch frequencies was propagated through Eq.~(\ref{eq:S17}) to obtain the pointwise coupling uncertainty. Uncertainty in the common molecular reference produces a shared systematic uncertainty and is treated separately from the pointwise error bars. The median coupling curves in Fig. 3(b) are shown only at times for which at least three detuning settings yield resolved frequency pairs.

\section{Ring-down decay rates and molecular linewidth}
\label{sec:decay}

The ring-down signal records the free decay of the coupled cavity--molecule system after the driving field has been removed. Ring-up and ring-down were fitted independently. Because the ring-up window contains both the driven response and the formation of the molecular coherence, ring-up decay constants are not used here to determine the homogeneous molecular linewidth. The lifetime analysis below is based only on the ring-down results.

The empty-cavity field lifetime is $\tau_{c} = 227 \pm 2~\mathrm{ns}$, corresponding to an intensity-FWHM linewidth of $\kappa_{c} = 1.402~\mathrm{MHz}$. The two-mode fit of the ring-down branch frequencies and linewidths (Sec.~\ref{sec:detuning}) gives

\begin{equation}
\tau_{m} = 6.3~\mu\mathrm{s},\qquad \gamma = \frac{1}{\pi\tau_{m}} = 51~\mathrm{kHz}.
\label{eq:S19}
\end{equation}

At resonance, the two polariton branches have approximately equal photon and molecular fractions, $\beta_{\pm} \simeq 1/2$. When $\gamma \ll \kappa_{c}$, their field lifetimes are

\begin{equation}
\tau_{\pm} = \frac{2}{\pi\left( \kappa_{c} + \gamma \right)} \simeq 2\tau_{c}.
\label{eq:S20}
\end{equation}

The measured near-resonant LP and UP field lifetimes, approximately 400 and 470~ns, are close to this value.

At large detuning, the molecule-like polariton retains a finite photon fraction and therefore remains weakly affected by cavity loss. Its measured lifetime is consequently shorter than the bare molecular coherence lifetime. The homogeneous molecular linewidth is obtained from the ring-down decay trend toward the $\beta \rightarrow 0$ limit. We therefore use the ring-down-only value in Eq.~(\ref{eq:S19}) as the final estimate of the molecular coherence linewidth.

\section{Room-temperature absolute check of the collective coupling}
\label{sec:rt}

To provide an absolute check of the collective coupling, we calculate the expected splitting from the measured OCS partial pressure and fixed spectroscopic quantities, without introducing an adjustable scale factor. Throughout this section, $\Omega$ and $\nu$ denote ordinary frequencies in hertz. For an OCS partial pressure $p_{\mathrm{OCS}}$, the number density of the $^{16}$O$^{12}$C$^{32}$S isotopologue that carries the observed line is $p/(k_B T)$ with $p = f p_{\mathrm{OCS}}$, where $f = 0.9374$ is its natural abundance; the rotational lines of the other isotopologues lie several GHz away and do not interact with the cavity mode. The predicted collective splitting is

\begin{equation}
\Omega_{\mathrm{pred}}^{2}(p) = \eta\frac{\nu_{76}\mu_{0}^{2}}{\pi\varepsilon_{0}\hbar}\frac{p}{k_{B}T}\frac{S_{76}}{3}\Delta q_{76}(T).
\label{eq:S21}
\end{equation}

Here $\mu_{0}$ is the permanent dipole moment of OCS, $S_{76} = 7$ is the Hönl--London line-strength factor for the $J = 7 \leftarrow 6$ transition, and $S_{76}/3$ accounts for the summed magnetic-sublevel coupling to one linearly polarized cavity mode. The product $S_{76}\mu_{0}^{2} = 3.5805$ D$^{2}$ equals the line strength listed in the CDMS catalog (entry 060503), which confirms the values of $\mu_{0}$ and $S_{76}$ used here. The thermal population difference per magnetic sublevel is

\begin{equation}
\Delta q_{76}(T) = \frac{\exp\left( - E_{6}/k_{B}T \right) - \exp\left( - E_{7}/k_{B}T \right)}{Q_{\mathrm{rv}}(T)},\qquad Q_{\mathrm{rv}}(T) = Q_{\mathrm{rot}}(T)Q_{\mathrm{vib}}(T).
\label{eq:S22}
\end{equation}

The spatial overlap factor is

\begin{equation}
\eta = \frac{\int_{\mathrm{gas}}n(r)\,|u(r)|^{2}\,d^{3}r}{n_{0}\int_{\mathrm{mode}}|u(r)|^{2}\,d^{3}r}.
\label{eq:S23}
\end{equation}

Here $u(r)$ is the cavity-mode field profile and $n_0$ is the uniform gas number density. For the static room-temperature measurement, OCS uniformly fills the cavity mode, so $n(r) = n_0$ and $\eta = 1$ exactly, independent of the mode geometry.

For the numerical prediction, we use $\nu_{76} = 85.1391034$ GHz, $\mu_{0} = 0.7152$ D, $S_{76} = 7$, $T = 295.25$ K (22.1 $^\circ$C, measured), $E_6/(hc) = 8.5199$ cm$^{-1}$, $E_7/(hc) = 11.3598$ cm$^{-1}$, $f = 0.9374$, 1 D $= 3.33564 \times 10^{-30}$ C m, and 1 Torr = 133.322 Pa. The effective polarized line strength is $S_{76}\mu_{0}^{2}/3 = 1.1935$ D$^{2}$.

The total rovibrational partition function is used because only the vibrational-ground-state population contributes to the measured transition; the $J = 7 \leftarrow 6$ lines of vibrationally excited OCS lie several hundred MHz from the $v = 0$ line, outside the cavity mode. We note that the CDMS intensities for OCS are referenced to a rotation-only partition function [$Q(300~\mathrm{K}) = 1028.65$] and are not corrected for isotopic abundance, so that both $Q_{\mathrm{vib}}$ and $f$ must be applied when catalog intensities are combined with a total number density. Using the OCS fundamental frequencies 520.4, 859.0, and 2062.2 cm$^{-1}$, with the bending mode counted twice, gives

\[Q_{\mathrm{rv}}(295.25~\mathrm{K}) = Q_{\mathrm{rot}} Q_{\mathrm{vib}} = 1011.9 \times 1.198 = 1211.9,\]

and therefore

\[\Delta q_{76}(295.25~\mathrm{K}) = 1.088 \times 10^{-5}.\]

Substitution into Eq.~(\ref{eq:S21}) gives $\Omega^{2}_{\mathrm{pred}}/p = 1.371 \times 10^{14}$ Hz$^{2}$/Torr per Torr of $^{16}$O$^{12}$C$^{32}$S and, per Torr of natural-abundance OCS,

\[\Omega^{2}_{\mathrm{pred}}/p_{\mathrm{OCS}} = f \times 1.371 \times 10^{14}~\mathrm{Hz^2/Torr} = 128.6~\mathrm{MHz^2/Torr}.\]

The room-temperature data set comprises two independent series of eight static fills each, from 0.094 to 0.80 Torr, recorded at 22.1--22.3 $^\circ$C at full drive amplitude and at 0.53 of it, together with empty-cavity and residual-gas references, each record consisting of 61 one-microsecond drive frames. Pressures were read with a 10 Torr capacitance manometer zeroed at the pumped-out base pressure ($7 \times 10^{-6}$ Torr), and the background of residual gas that accumulates while the chamber is valved off (0.09--0.11 Torr, read immediately before each record) was subtracted, so the recorded values are OCS partial pressures. Ring-down records of the residual background alone show a single cavity pole with no polariton structure, confirming that the background contains no significant OCS. For each fill the 61 complex fields were phase-aligned on the last 200 ns of the drive and averaged, the free decay was fitted as a sum of damped complex sinusoids starting 50 ns after the calibrated drive edge, and the lower- and upper-polariton poles were extracted. Each series and its reference were then fitted jointly with the complex two-mode model, with a common molecular frequency $\nu_{m}$ and a common empty-cavity linewidth $\kappa_{c}$ and, for each pressure, a cavity frequency, a coupling $\Omega_{i}$ and a molecular linewidth $\gamma_{i}$. Uncertainties were propagated from circular block-bootstrap resamples of the frames. In this model the LP and UP field lifetimes $\tau_{j}$ satisfy

\begin{equation}
{\bar{\Gamma}}_{j,i} = \left\langle \frac{1}{\pi\tau_{j,k}} \right\rangle_{k},\qquad \gamma_{i} = {\bar{\Gamma}}_{\mathrm{LP},i} + {\bar{\Gamma}}_{\mathrm{UP},i} - \kappa_{c},
\label{eq:S24}
\end{equation}

where $j \in \{\mathrm{LP}, \mathrm{UP}\}$ and $\kappa_{c} = 1.50$ MHz is the fitted empty-cavity linewidth (1.501 and 1.496 MHz for the two series). The fitted molecular widths, after subtraction of the foreign-gas broadening by the residual background (7.5 MHz/Torr FWHM), follow $\gamma_{i} = 0.14 + 12.66\,p_{\mathrm{OCS}}$ MHz at full drive and $0.31 + 12.09\,p_{\mathrm{OCS}}$ MHz at reduced drive, i.e. a self-broadening coefficient of 6.1--6.3 MHz/Torr (HWHM) and a residual width close to the Doppler width.

\begin{equation}
\begin{aligned}
D_{i} & = \nu_{+ ,i} - \nu_{- ,i}, \\
\delta_{i} & = \nu_{+ ,i} + \nu_{- ,i} - 2\nu_{m}, \\
\Omega_{i}^{2} & = \left( D_{i}^{2} - \delta_{i}^{2} \right)\left\lbrack 1 + \frac{\left( \kappa_{c} - \gamma_{i} \right)^{2}}{4D_{i}^{2}} \right\rbrack.
\end{aligned}
\label{eq:S25}
\end{equation}

For measurements taken exactly at zero bare detuning, $\delta_{i} = 0$, and Eq.~(\ref{eq:S25}) reduces to

\[\Omega_{i}^{2} = D_{i}^{2} + \left( \frac{\kappa_{c} - \gamma_{i}}{2} \right)^{2}.
\]

The damping correction becomes increasingly important at high pressure because the molecular linewidth increases and exceeds the empty-cavity linewidth; at 0.73 Torr it accounts for 22\% of $\Omega^{2}$. Fig. 4 shows both $D^{2}$ and $\Omega^{2}$.

Unweighted linear fits give $\Omega^{2} = (120.3 \pm 2.4)\,p_{\mathrm{OCS}} + (3.0 \pm 1.2)$ MHz$^{2}$ at full drive and $\Omega^{2} = (120.2 \pm 0.9)\,p_{\mathrm{OCS}} + (2.9 \pm 0.5)$ MHz$^{2}$ at 0.53 of the drive amplitude, with point scatters of 1.5 and 0.6 MHz$^{2}$ rms; the combined sixteen points give a slope of ($120.2 \pm 1.2$) MHz$^{2}$/Torr, i.e. $0.935 \pm 0.009$ of the parameter-free prediction. The two drive levels, which differ by a factor of 3.6 in intensity, give slopes equal to within 0.1\%, so the coupling is in the linear regime: saturation of the transition affects the inferred coupling by less than 1\% over this pressure range. The small common intercept corresponds to 0.025 Torr and is attributed to the zero stability of the manometer; it does not affect the slope, and the slope obtained from the points below 0.4 Torr alone, where the damping correction is below 10\% of $\Omega^{2}$, is the same (121 MHz$^{2}$/Torr). An earlier series of ten fills recorded in October 2026 with a different capacitance manometer, whose zero had to be inferred from the data, gave $0.955 \pm 0.025$ of the prediction, and a further series at a tenth of the density gave $0.98 \pm 0.07$. The measured collective coupling therefore agrees with the prediction from the transition moment, thermal populations, and gas density to within 7\%, with no adjustable parameter; the residual is common to both manometers and both drive levels and is within the combined uncertainty of the gauge span calibration and the spectroscopic inputs.

\section{Hyperfine structure of the \texorpdfstring{N$_2$O $N = 4 \leftarrow 3$}{N2O N = 4-3} line}
\label{sec:hf}

\begin{figure}[tb]
\includegraphics[width=\textwidth]{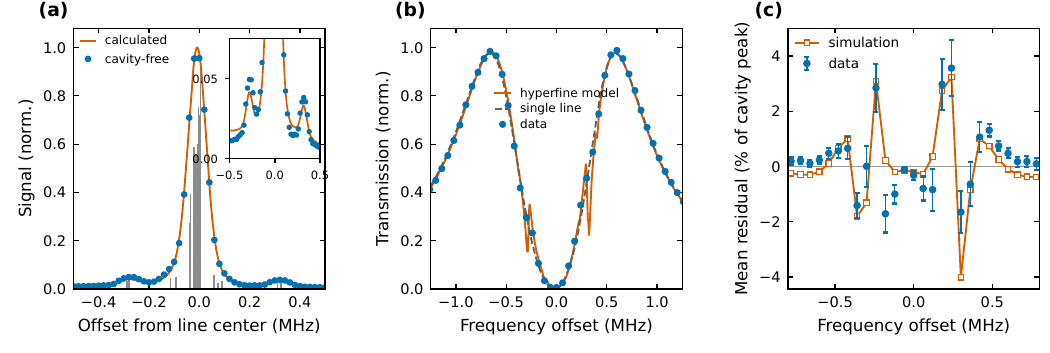}
\caption{Hyperfine structure of the N$_{2}$O $N = 4 \leftarrow 3$ line. (a) Cavity-free spectrum (circles) and the calculated hyperfine pattern with a common pseudo-Voigt profile of 80 kHz FWHM (line); vertical lines, calculated components; inset, expanded vertical scale. (b) On-resonance spectrum of Fig. 1c (circles) with the single-line fit (dashed line) and the fit including the calculated hyperfine components (solid line), both with the cavity frequency and linewidth fixed at the empty-cavity values. (c) Mean residual of single-line fits to the 22 scans within 2.2 MHz of resonance (circles; error bars, standard error of the mean) and the same quantity for synthetic spectra generated from the hyperfine model on the experimental frequency grid (squares).}
\label{fig:S3}
\end{figure}

The two $^{14}$N nuclei ($I = 1$) of N$_{2}$O give the $N = 4 \leftarrow 3$ line a nuclear quadrupole hyperfine structure that is not included in the two-mode fits. We calculated it from the measured quadrupole coupling constants ($-0.7767$ MHz for the terminal and $-0.2694$ MHz for the central nitrogen) and spin--rotation constants~\cite{casleton1975}, by diagonalizing the hyperfine Hamiltonian separately in $J = 3$ and $J = 4$ and evaluating the electric-dipole line strengths between the eigenstates (vertical lines in Fig.~\ref{fig:S3}(a)). Of the total integrated line strength, 92\% lies within 30 kHz of the unsplit frequency and 96\% within 150 kHz. Two satellite groups, each carrying 2.1\% of the total, are centered at $-0.27$ and +0.33 MHz. Figure~\ref{fig:S3}(a) compares the calculated pattern with the cavity-free spectrum (Sec.~\ref{sec:setup}), using a single fitted pseudo-Voigt profile of 80 kHz FWHM for all components. The satellites are observed 0.26 MHz below and 0.33 MHz above the main peak, within approximately 10 kHz of the calculated positions, and the calculated pattern reproduces the spectrum with an rms deviation of 0.8\% of its peak. The observed satellites are stronger relative to the main peak than calculated. Allowing the strengths of the two satellite groups to vary independently in the fit gives $1.7 \pm 0.2$ and $1.4 \pm 0.2$ times the calculated values; the size of this excess depends on the assumed lineshape ($1.4 \pm 0.3$ and $1.0 \pm 0.4$ for a Gaussian profile).

To include the hyperfine structure in the transmission, the molecular term $g^{2}/(\gamma/2 - i\Delta_{m})$ in Eq.~(\ref{eq:S5}) is replaced by $g^{2} \sum_{k} w_{k}/[\gamma/2 - i(\Delta_{m} - \delta_{k})]$, where $\delta_{k}$ and $w_{k}$ are the calculated offsets and fractional strengths of the components ($\sum_{k} w_{k} = 1$), which share the width $\gamma$. The normalization preserves the total collective coupling, and no free parameters are added. Figure~\ref{fig:S3}(b) compares this model with the single-line model for the on-resonance spectrum of Fig. 1c, with the cavity frequency and linewidth fixed at the empty-cavity values as in the Letter. The polariton peaks are nearly unchanged. Each satellite group lies between the main line and a polariton peak, and the model predicts a narrow dispersive feature there, with a transmission maximum just inside the satellite and a minimum at the satellite frequency. These predicted features are about 30 kHz wide, narrower than the 60 kHz frequency step of the scans, so their profiles are not resolved in the present data.

To compare with the data we used the 22 scans with the cavity within 2.2 MHz of the line. Each scan was fitted with the single-line model, and the residuals were averaged over the scans at each probe frequency (Fig.~\ref{fig:S3}(c), circles). The same procedure was applied to synthetic spectra generated from the hyperfine model on the experimental frequency grid and fitted with the single-line model (squares). The synthetic spectra use parameters obtained by fitting the hyperfine model to the same scans, so the comparison is descriptive and is not an independent test. The data show excess transmission near $\pm 0.24$ MHz (2.8\% and 3.6\% of the empty-cavity peak) close to that in the simulation (3.1\% and 3.2\%), but several neighboring points differ, in some cases in sign. In the detuned scans the narrow molecule-like polariton peak falls in the same frequency range and is also coarsely sampled. The correspondence suggests that the hyperfine satellites contribute to the structure near line center; the present frequency sampling precludes a definitive assignment of the individual features.

All fits were repeated from multiple starting values. Including the calculated hyperfine structure lowers the fitted $\Omega$ by 1.8\% for the spectrum in Fig. 1c (2.1\% if the cavity parameters are also varied), by 0.4\% for the global fit to the full map, and by 1.8\% on average for the 22 individual scans (range 0 to 5\%). In the individual fits $\kappa_{c}$ changes by 1.4\% on average in magnitude and by at most 2.3\%. The hyperfine model does not improve the fit to Fig. 1c (rms residual 1.4\% of the empty-cavity peak, compared with 1.2\% for the single line) or to the full map (4.2\% and 3.9\%), and improves the individual fits modestly (pooled rms 1.3\% and 1.5\%).

The fitted molecular linewidth is more sensitive to the assumed lineshape: the median $\gamma$ over the individual scans is 23 kHz for the single line and 14 kHz with the hyperfine structure included. Nor is $\gamma$ directly comparable with the 80 kHz width of the cavity-free line. That profile is predominantly Gaussian, as expected for inhomogeneous broadening, whereas $\gamma$ is the Lorentzian width of the model oscillator. The polariton peaks lie about 0.6 MHz from line center, where the transmission is governed by the Lorentzian wings of the molecular response, and inhomogeneous broadening that is small compared with $\Omega$ has little effect on them~\cite{houdre1996}. Consistent with this, the hyperfine pattern convolved with a Gaussian of 80 kHz FWHM fits the spectrum of Fig. 1c about as well as the single line (rms 1.3\% and 1.2\%), with $\Omega$ lower by 2.7\% and $\gamma = 13$ kHz. The $\gamma$ reported in the Letter is therefore an effective linewidth and is not interpreted as the intrinsic molecular coherence decay rate.

Inclusion of the hyperfine structure thus changes the extracted collective coupling by 2--3\% for the on-resonance spectrum and by less than 0.5\% for the full dispersion map, which justifies the single-oscillator treatment adopted in the Letter. Measurements with finer frequency steps near line center would allow the coupling of the individual hyperfine groups to the cavity mode to be examined.

\bibliography{refs}